\documentclass[runningheads]{llncs}
\usepackage[T1]{fontenc}
\usepackage{placeins}
\usepackage{float}
\usepackage{graphicx}
\usepackage{booktabs}
\usepackage{tabularx}
\usepackage{array}
\usepackage{url}
\usepackage{microtype}
\newcommand{\topk}{\texttt{top\_k}}
\newcommand{\ctxchars}{\texttt{context\_chars}}

\newcolumntype{Y}{>{\raggedright\arraybackslash}X}

\begin{document}
\title{Automating Low-Code RAG Agent Service Operations through Diagnosis and Improvement Guidance}
\titlerunning{Improvement Diagnosis and Guidance for RAG Agent Operations}
\author{Heeyong Eun \and Seungyeon Chung \and Hyejee Park}

\authorrunning{H. Eun et al.}

\institute{
KPMG Korea, Seoul, South Korea\\
\email{heeyonge@gmail.com}\\
\email{seungyeonchung@kr.kpmg.com}\\
\email{hyejeepark@kr.kpmg.com}
}
\maketitle

\begin{abstract}
Enterprise low-code AI agent platforms enable business users
to configure retrieval-augmented generation (RAG) agents,
creating a need for operational services that identify
improvement targets and provide actionable guidance.

This paper presents an automated service that identifies
RAG-agent improvement targets and generates evidence-based
improvement guidance. The proposed approach combines
standardized execution traces with RAG-specific diagnosis
to track evidence across retrieval candidates, document
selection, context construction, and model input.

We evaluated 200 controlled RAG executions derived from
100 HotpotQA questions, generating 800 diagnostic reports
under four experimental conditions. Mean report-quality
scores were 24.49 for the baseline, 23.84 for log-format
standardization alone, 36.73 for RAG-specific diagnosis,
and 56.53 for the proposed approach. RAG-specific diagnosis
improved the score by 12.24 points over the baseline,
while the proposed approach achieved a further 19.80-point
improvement, yielding an overall gain of 32.04 points.

Future research will extend evaluation to normal executions
and diverse RAG architectures, identify essential and
optional logging steps, and automate concrete configuration
and source-code improvement guidance for service operations.

\end{abstract}

\section{Introduction}

Low-code/no-code platforms enable employees beyond dedicated development teams to configure conversational AI applications \cite{grutzner2026empowering}. Combined with retrieval-augmented generation (RAG), they also support question-answering agents that use organizational documents \cite{lewis2020rag}. Operational support remains important after configuration. An interview study of industrial RAG applications reported that evaluation is largely performed by humans and identified quality assessment as a practical challenge \cite{brehme2025ragindustry}. A study of production AI agents likewise identified reliability as a major challenge and found that human evaluation remains prevalent \cite{pan2026measuringagents}. These findings motivate services that help operators assess RAG executions and determine appropriate improvement actions.

A missing fact in a RAG answer does not by itself identify the processing step that needs attention. The required evidence may be absent from retrieval candidates, excluded during document selection, or removed when selected text is assembled into the model context. Although the visible outcome may be similar, the appropriate change target differs across search, selection, and context construction. Recent work has investigated diagnosis and reporting from agent execution traces \cite{barke2026agentrx,yang2026tracesir} and stage-level fault localization in RAG pipelines \cite{naveed2026raglog}. For operational improvement, the diagnosed processing step must also be connected to a specific change target and a way for staff to verify the proposed adjustment.

\noindent\textbf{Research objective.}
This project develops an automated service for identifying
RAG-agent improvement targets and preparing evidence-based
change guidance for operators of low-code platforms.
We investigate two questions:

\begin{itemize}
    \item \textbf{RQ1:}
    How can evidence across RAG execution stages support
    improvement-target identification and operator-verifiable
    change guidance?

    \item \textbf{RQ2:}
    What differences in diagnostic-report quality result from
    log-format standardization, RAG-specific diagnosis, and
    the proposed extended-observation workflow?
\end{itemize}

The contributions are threefold: (i) a structured cross-stage observation design that connects RAG execution evidence; (ii) an automated diagnosis procedure that links this evidence to a change target, recommended action, and verification condition; and (iii) a four-condition evaluation on 200 controlled RAG runs that compares log-format conversion, RAG-specific diagnosis, and the integrated observation-and-guidance workflow.

\section{Related Work and Research Gap}
\label{sec:background}

\subsection{Trace-based Agent Diagnosis and Operational Reporting}

Trace-based diagnosis has been studied as a means of identifying
failures and their underlying causes in complex AI agent executions.
TraceSIR structures long execution trajectories using TraceFormat,
identifies failures and root causes, and produces analysis reports
containing optimization suggestions \cite{yang2026tracesir}.
It was evaluated on 150 failed executions from three agentic
task settings: deep research, function calling, and coding.
TraceSIR also introduces ReportEval, a protocol for evaluating
diagnostic reports along five dimensions: Overall Structure (OS),
Error Analysis (EA), Root Cause Analysis (RCA),
Optimization Analysis (OA), and Overall Impact (OI).
Each dimension is scored from 0 to 10, and the equally weighted
scores are normalized to a 100-point overall score.
ReportEval therefore provides an established basis for assessing
both diagnostic accuracy and the practical usefulness of
improvement recommendations.

AgentRx addresses failure attribution by synthesizing constraints
from execution trajectories and task requirements, checking them
against individual execution steps, and identifying critical
failure steps and categories using evidence-backed validation
logs \cite{barke2026agentrx}. Its evaluation covers 170 failed
trajectories across 11 task settings, demonstrating the value
of combining execution evidence with task-specific constraints.
For platform-orchestrated workflows, AgentFail analyzes 307
failure cases collected from two low-code agent workflow
platforms \cite{ma2026agentfail}. It investigates failure
manifestations, root causes, repair strategies, and repair
difficulty, showing how failures in platform-based workflows
can require different types of corrective actions.

More specifically for RAG pipelines, RAGLog transforms
heterogeneous execution logs into a common representation
of RAG processing stages and combines rule-based,
embedding-based, and LLM-based checks for fault localization
\cite{naveed2026raglog}. It introduces a dataset of 3,134 runs
from five RAG pipelines and evaluates localization on both
naturally occurring and injected faults. RAGLog demonstrates
that stage-level faults can be identified from execution
records without requiring reference answers or source-code
instrumentation.

\subsection{RAG Evaluation, Error Analysis, and Improvement}

Existing RAG evaluation research provides methods for examining
retrieval and generation quality. RAGAS introduces reference-free
metrics for assessing properties of retrieved context and
generated responses, including faithfulness and answer relevance
\cite{es2024ragas}. ARES evaluates context relevance,
answer faithfulness, and answer relevance using trained
lightweight language-model judges and a small amount of
human-annotated data for prediction-powered inference
\cite{saadfalcon2024ares}.

Beyond aggregate quality scores, RAGVUE provides explainable
diagnostic evaluation of retrieval quality, answer relevance
and completeness, and claim-level faithfulness
\cite{murugaraj2026ragvue}. Its evaluation demonstrates
that fine-grained diagnostic explanations can reveal
failures that conventional aggregate metrics overlook.
Leung et al.\ develop a taxonomy of RAG errors,
provide practical guidance for addressing different
error types, and introduce an automated evaluation
method aligned with the taxonomy \cite{leung2026ragerrors}.
These studies establish approaches for distinguishing
different RAG failure characteristics rather than relying
only on overall answer quality.

RAG debugging research also examines how developers can
identify and modify problematic components.
The raggy system supports interactive debugging and
``what-if'' analysis of RAG configurations, allowing
developers to examine the effects of parameter changes
without repeatedly performing expensive preprocessing
\cite{lauro2026raggy}.

Research on RAG improvement provides techniques for
different processing problems. Corrective Retrieval
Augmented Generation (CRAG) evaluates the relevance of
retrieved documents and applies corrective retrieval
actions, including external knowledge supplementation,
when retrieval quality is insufficient \cite{yan2024crag}.
RECOMP studies extractive and abstractive compression
of retrieved documents before generation, reducing
context length while retaining information useful
for downstream tasks \cite{xu2023recomp}.
These approaches demonstrate that retrieval correction
and context construction require different improvement
strategies.

RAG architectures further differ in their retrieval
structures. LightRAG incorporates graph-structured
knowledge and dual-level retrieval to represent
relationships between entities \cite{guo2025lightrag}.
OG-RAG uses domain-specific ontologies to construct
hypergraph representations and retrieve factual
knowledge grounded in domain relationships
\cite{sharma2025ograg}. These architectures introduce
processing structures beyond conventional document
ranking and context assembly.

\subsection{Execution-Observation Standards}

OpenInference defines semantic conventions for tracing
LLM applications, including span types such as LLM,
RETRIEVER, RERANKER, CHAIN, TOOL, and AGENT
\cite{openinference_semconv}. It also defines attributes
for retrieved documents, document identifiers, content,
and relevance scores, enabling structured representation
of retrieval and related application operations.

OpenTelemetry provides a broader framework for
distributed tracing and observability. Its Generative AI
semantic conventions define attributes for model
invocations, requested and responding models,
token usage, execution status, and input/output
messages \cite{opentelemetry_genai_v138}.
In version 1.38.0, model input and output message
content can be captured through opt-in attributes.
The conventions therefore support the representation
of both execution metadata and selected application
content.

These standards provide common representations
for individual operations and their recorded attributes.
RAGLog further demonstrates that OpenTelemetry traces
with OpenInference attributes can be mapped to
RAG processing stages for automated fault localization
\cite{naveed2026raglog}.

\subsection{Research Gap}

The reviewed studies establish complementary capabilities:
execution-based failure attribution and reporting,
RAG quality evaluation and error classification,
retrieval and context improvement techniques,
and standardized execution observation.

TraceSIR provides actionable optimization suggestions,
AgentFail examines repair strategies, RAGVUE explains
diagnostic findings, and RAGLog localizes faults across
RAG stages. However, the reviewed approaches do not
directly evaluate an operator-oriented workflow that
systematically connects evidence across retrieval
candidates, document selection, and model-input
construction to specific RAG configuration or processing
changes and their verification conditions.

This leaves an operational research problem:
how stage-level execution evidence can support
the identification of improvement targets and the
generation of actionable, verifiable change guidance
for RAG agents managed through low-code platforms.

\section{Proposed Service and Pilot Method}
\label{sec:approach}

\subsection{Service-operations workflow}

\begin{figure}[t]
\centering
\includegraphics[width=\textwidth]
{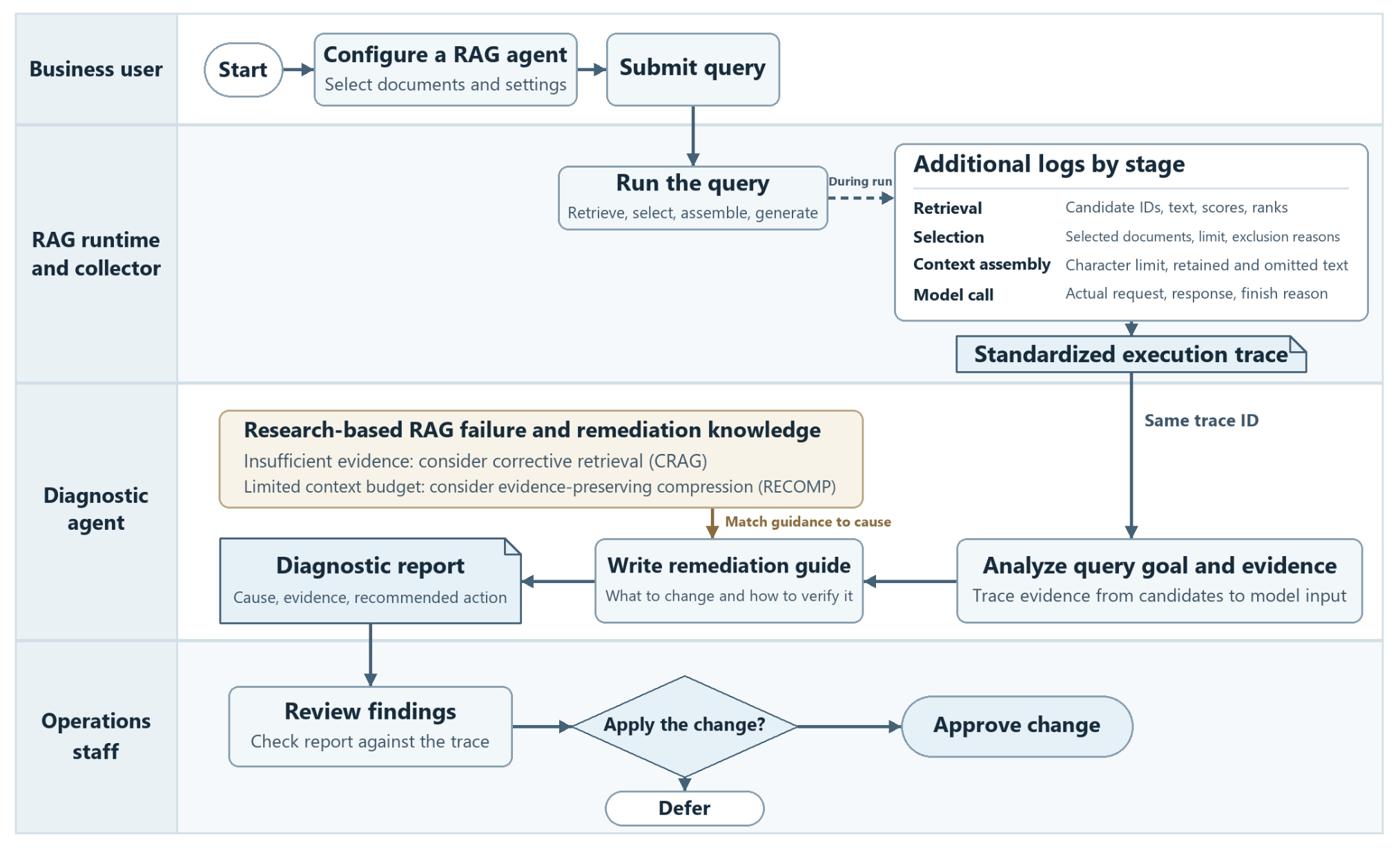}
\caption{Service-operations workflow from RAG execution
evidence to operator-reviewed change guidance.}
\label{fig:workflow}
\end{figure}

Figure~\ref{fig:workflow} presents the service-operations
workflow. A business user configures a RAG agent and submits
a query. The RAG runtime records execution evidence, which a
diagnostic agent analyzes against the query requirements.
The diagnostic agent identifies the processing stage and
configuration relevant to a detected problem, then generates
an evidence-based report specifying a change target, a
recommended action, and a verification check. Operations
staff review the report and decide whether to apply the
proposed change.

\subsection{Execution observation and diagnosis}

The prototype records each execution in OTLP JSON. A trace
identifier associates the query and its runtime configuration
with retrieval, document selection, context assembly, and
model invocation. Span identifiers locate the recorded
operations, while document identifiers link a candidate
document to its selection status and the portion transferred
to the model. OpenInference and OpenTelemetry GenAI
conventions are used for their corresponding spans and
inference attributes
\cite{openinference_semconv,opentelemetry_genai_v138}.
Table~\ref{tab:observations} specifies the additional
application-level observations collected at the RAG
processing boundaries.

\begin{table}[htbp]
\caption{Additional observations at RAG processing
boundaries and their diagnostic purpose.}
\label{tab:observations}
\centering
\begingroup
\small
\setlength{\tabcolsep}{4pt}
\renewcommand{\arraystretch}{1.16}
\begin{tabularx}{\textwidth}{
@{}
>{\raggedright\arraybackslash}p{2.30cm}
>{\raggedright\arraybackslash}X
>{\raggedright\arraybackslash}X
@{}
}
\toprule
Capture boundary &
Recorded evidence &
Diagnostic purpose \\
\midrule

Candidate ranking &
Document IDs, text, ranks, and scores &
Check whether required evidence reached the candidate list. \\

\addlinespace[2pt]

Document selection &
Selected IDs, \topk, and unselected candidates &
Check whether relevant candidates were excluded by selection. \\

\addlinespace[2pt]

Context assembly &
\ctxchars\ and retained or omitted text ranges &
Check whether selected evidence was lost during context
construction. \\

\addlinespace[2pt]

Model invocation &
Actual model input and output &
Check what evidence reached the generator and how it was used. \\

\bottomrule
\end{tabularx}
\endgroup
\end{table}
\FloatBarrier

For each query, the diagnostic agent identifies the entities,
relationships, and answer conditions requested by the user.
It checks whether supporting evidence appears in the ranked
candidates, survives document selection, and remains in the
model input; it then compares the generated response with
the available evidence and query requirements.

The stage-level findings are mapped to a change target and
a verification condition. Remediation guidance draws on
corrective retrieval for retrieval-related problems
\cite{yan2024crag} and evidence preservation or compression
for context-related problems \cite{xu2023recomp}.
The resulting report includes the diagnosed cause,
supporting trace references, a recommended setting or
processing change, and a post-change check. Each report
is generated with a single diagnostic-model call.

\subsection{Controlled cases and comparison conditions}

The pilot uses 100 questions from the HotpotQA distractor
validation set, together with their reference answers and
supporting facts \cite{yang2018hotpotqa}. The RAG pipeline
ranks documents using BM25 \cite{robertson2009bm25},
selects the top \topk\ documents, and assembles up to
\ctxchars\ characters of context for generation.

Each question is evaluated under two configured evidence-loss
conditions: (i) a \emph{selection limit}, where a required
evidence document is ranked below \topk, and
(ii) a \emph{context limit}, where the document is selected
but a required passage is omitted from the assembled model
input. The 100 questions therefore produce 200
question--configuration cases.

Reference failure locations, causes, and change targets
are determined by comparing the configured limits with
document ranks, selection results, and the text actually
transferred to the model.

Each case is analyzed under four conditions, yielding
800 diagnostic reports. Table~\ref{tab:conditions}
specifies the inputs and diagnostic instructions for
each condition.

\begin{table}[htbp]
\caption{Pilot conditions: execution evidence and
diagnostic instructions.}
\label{tab:conditions}
\centering
\begingroup
\small
\setlength{\tabcolsep}{4pt}
\renewcommand{\arraystretch}{1.18}
\begin{tabularx}{\textwidth}{
@{}
>{\raggedright\arraybackslash}p{1.98cm}
>{\raggedright\arraybackslash}X
>{\raggedright\arraybackslash}X
@{}
}
\toprule
Condition &
Evidence supplied to the diagnostic agent &
Diagnostic instructions \\
\midrule

Baseline &
Original RAG execution log &
General diagnosis \\

\addlinespace[2pt]

A &
Same observed values, represented as OpenInference spans &
Same general diagnosis \\

\addlinespace[2pt]

B &
Same original log as Baseline &
RAG-specific goal, stage, and remediation analysis \\

\addlinespace[2pt]

P (proposed) &
Extended standardized trace from the same question and
configuration, including candidate, selection, context,
and model-input evidence &
RAG-specific diagnosis using the additional stage evidence \\

\bottomrule
\end{tabularx}
\endgroup
\end{table}
\FloatBarrier

The Baseline--A contrast tests log representation while
holding the recorded values and diagnostic instructions
fixed. Baseline--B tests RAG-specific diagnostic instructions
on the same original log. B--P compares the existing-log
RAG diagnosis with the proposed extended-observation and
evidence-analysis workflow. In P, the same question and
configuration are rerun to collect the additional
execution-boundary observations.

\subsection{Diagnostic-report assessment}
\label{sec:method}

Diagnostic reports were generated with
\texttt{gpt-4.1-mini-2025-04-14} at temperature 0 and an
initial output limit of 1,100 tokens. Six reports in P
that reached the output limit were regenerated with a
4,096-token limit. The analysis also includes a comparison
that excludes the same six cases from all four conditions.

Report quality was evaluated using five dimensions adapted
from \emph{ReportEval}, introduced by TraceSIR
\cite{yang2026tracesir}: Overall Structure (OS),
Error Analysis (EA), Root Cause Analysis (RCA),
Optimization Analysis (OA), and Overall Impact (OI).

In this study, these dimensions assess report clarity,
identification of the evidence-loss problem, causal
localization, specificity and applicability of the proposed
change, and usefulness to operations staff.

A separate \texttt{gpt-5-2025-08-07} judge assessed each
of the 800 reports once. The judge received the query,
execution configuration, log, reference failure location
and cause, reference change guide, and generated report;
the condition label was not disclosed.

Each dimension was scored from 0 to 10. The composite
report-quality score was calculated as
$2\times(\mathrm{OS}+\mathrm{EA}+\mathrm{RCA}
+\mathrm{OA}+\mathrm{OI})$,
yielding a 0--100 scale.

The final human-review material was retained for examining
individual diagnoses against their execution evidence;
the aggregate scores reported in Sect.~\ref{sec:results}
are the LLM-judge scores.

Paired 95\% intervals were calculated using 3,000
bootstrap resamples at the original-question level,
keeping each question's two configured runs together.

\section{Evaluation Results}
\label{sec:results}

\subsection{Four-condition Report Quality}

Table~\ref{tab:results} presents the mean diagnostic-report
scores for the four experimental conditions, with 200
reports per condition. The proposed method (P) achieved the highest composite
score of 56.53/100, exceeding Baseline by 32.04 points
(95\% interval: 27.24--36.87). Changing only the log representation (A) resulted in
a score of 23.84, compared with 24.49 for Baseline
(difference: $-0.65$; 95\% interval: $-2.51$ to 1.28).
Thus, log-format conversion alone did not improve
report quality. Applying RAG-specific diagnosis to the original logs
(B) increased the composite score to 36.73, an improvement
of 12.24 points over Baseline
(95\% interval: 9.57--15.04).

The proposed method further increased the score by
19.80 points over B
(95\% interval: 15.22--24.55).
These comparisons show the improvement achieved through
RAG-specific diagnosis and the additional improvement
obtained by combining it with extended execution
observations and evidence-based analysis.

\begin{table}[H]
\caption{Mean diagnostic-report quality scores across
200 cases per condition. Each dimension is scored
out of 10, and the composite out of 100.}
\label{tab:results}

\centering
\begingroup
\small
\setlength{\tabcolsep}{3pt}
\renewcommand{\arraystretch}{1.18}

\begin{tabular*}{\textwidth}{
@{\extracolsep{\fill}}
lrrrrrr
@{}
}
\toprule
Condition & OS & EA & RCA & OA & OI & Composite \\
\midrule

Baseline
& 4.425 & 2.205 & 1.205 & 1.885 & 2.525 & 24.49 \\

A (format only)
& 4.330 & 2.180 & 1.220 & 1.840 & 2.350 & 23.84 \\

B (RAG diagnosis)
& 5.200 & 3.655 & 2.215 & 3.575 & 3.720 & 36.73 \\

P (proposed)
& \textbf{6.490}
& \textbf{5.430}
& \textbf{4.945}
& \textbf{5.705}
& \textbf{5.695}
& \textbf{56.53} \\

\bottomrule
\end{tabular*}

\endgroup
\end{table}

\subsection{Results by Evidence-Loss Mechanism}

The proposed method achieved higher report-quality
scores for both controlled evidence-loss mechanisms. For selection-limit cases, the mean composite scores
were 28.96 for Baseline, 25.82 for A, 45.02 for B,
and 52.80 for P. The proposed method exceeded B
by 7.78 points. For context-limit cases, the corresponding scores
were 20.02, 21.86, 28.44, and 60.26.
Here, P exceeded B by 31.82 points. A sensitivity analysis excluded the six reports
regenerated with a higher output-token limit.
Across the remaining 194 cases, the mean scores
were 24.65 for Baseline, 23.84 for A, 36.40 for B,
and 56.52 for P. The ordering of the four
conditions remained unchanged.

\subsection{Evidence-Based Diagnosis and Change Guidance}

The following cases illustrate how the compared
diagnostic methods identified different improvement
targets and produced corresponding change guidance.

\paragraph{RAG-specific diagnosis (P007).}

P007 asked which town was depicted in several works
by the artist after whom the Lowry Hotel was named.
The required evidence identifying Pendlebury,
Lancashire, was removed during context construction
because of a 546-character limit. Baseline focused on the discrepancy between the
generated answer and the retrieved documents,
recommending changes to generation or post-processing. In contrast, B identified context assembly as the
cause of evidence loss and recommended preserving
the required passage in the model input. The diagnostic-report scores were 32 for Baseline
and 84 for B. This case shows how RAG-specific
stage analysis identified a more precise change
target using the original execution observations.

\paragraph{Extended candidate and selection
observations (R001).}

R001 asked where the band whose first studio album
was \emph{Honky Tonks and Cheap Motels} was based. A document containing the required location,
``Flint, Michigan,'' was ranked third among the
retrieval candidates. However, the configured
\texttt{top\_k}=2 excluded it from the selected
documents. B found no location evidence in the selected
documents and recommended rewriting the retrieval
query. Using the extended trace, P identified that the
required document was already present among the
candidates but had been excluded by the selection
limit. It therefore recommended increasing
\texttt{top\_k} to at least three and verifying
that the required document was selected and
forwarded to the model. The report scores were 62 for B and 84 for P. The additional candidate and selection observations
enabled a change recommendation directed at the
actual exclusion point.

\paragraph{Extended context-transfer observations
(P001).}

P001 used the same question as R001 but a different
evidence-loss mechanism. The required document was selected, but the
\texttt{context\_chars}=940 limit removed the
supporting passage before model invocation. B treated the required evidence as preserved and
recommended revising the generation prompt. P compared the selected document with the actual
model input, identified the omitted passage,
and recommended adjusting the context budget or
construction procedure. The corresponding
verification check was to confirm that the
required passage remained in the model request
after the change. Together, R001 and P001 show that extended
observations distinguish evidence excluded during
document selection from evidence removed during
context construction, leading to different
change targets and verification guidance.


\section{Discussion and Scope}
\label{sec:limits}

The four-condition evaluation highlights the importance
of combining RAG-specific diagnostic reasoning with
execution evidence. Converting existing logs into a
standardized representation alone did not improve report
quality, whereas RAG-specific diagnosis produced a
substantial improvement. The proposed workflow achieved
further gains by incorporating additional observations
across RAG processing stages into the diagnostic analysis.

The case studies demonstrate the operational significance
of these findings. R001 and P001 exhibited comparable
missing-evidence symptoms but required different change
targets. In R001, the relevant document was excluded
during selection, whereas in P001, the required passage
was removed during context construction. By distinguishing
these processing boundaries, the proposed workflow
generated change guidance directed at the corresponding
configuration settings. This distinction is important
for supporting operators in identifying where and how
a RAG agent should be improved.

The evaluation also identified an issue in the consistency
of diagnostic explanations. In R036, the proposed report
correctly identified a relevant candidate at rank nine
excluded by \texttt{top\_k}=8, but part of its explanation
described the required fact as absent from the source
documents. Furthermore, exact agreement between reported
span locations and reference processing stages was
observed in 64 cases for B and 52 cases for P.
These findings distinguish overall report quality
from the precision of evidence localization and
the internal consistency of diagnostic explanations.

The current evaluation covers 200 controlled executions
from one BM25-based RAG pipeline, with evidence loss
introduced through document selection and context
construction. Other retrieval architectures, including
graph-based LightRAG \cite{guo2025lightrag} and
ontology-grounded RAG \cite{sharma2025ograg}, as well
as normal executions and naturally occurring failures,
remain outside the evaluated scope.

The experimental comparisons establish the effects
of log representation, RAG-specific diagnosis, and
the integrated extended-observation workflow.
The contribution of individual additional observations
has not yet been separately measured. The evaluation
used one LLM-judge assessment per report, with completed
human-review material available for examining diagnostic
findings.

The extended observations also increased diagnostic
input volume. Total input tokens were 642,031 for
Baseline, 1,031,831 for B, and 3,503,665 for P.
These measurements identify an operational trade-off
between the additional execution evidence used for
diagnosis and the resources required to analyze it.


\section{Future Research Plan}
\label{sec:future}

\paragraph{WP1: Validate improvement and no-change decisions.}
The current evaluation will be extended with correctly
operating RAG executions to assess whether the diagnostic
service distinguishes cases requiring improvement from
those requiring no change. Normal and faulty cases will
be evaluated against reference decisions to measure
improvement-detection precision and recall, including
the rate of unnecessary change recommendations.
This evaluation will establish the service's ability
to identify improvement needs without generating
unwarranted operational actions.

\paragraph{WP2: Extend diagnosis across heterogeneous RAG architectures.}
The diagnostic service will be evaluated on diverse
RAG architectures, including query rewriting, reranking,
hybrid retrieval, LightRAG \cite{guo2025lightrag},
and ontology-based approaches such as OG-RAG
\cite{sharma2025ograg}. Naturally occurring and
injected failures, including cases from RAGLog Faults
\cite{naveed2026raglog}, will be used to examine
diagnostic performance across different retrieval
structures. 

\paragraph{WP3: Identify essential and optional execution observations.}
Using the same executions, diagnostic model, and instructions, the experiments
will compare different combinations of ranked
candidates, document selection, context construction,
and model input/output observations. Their effects
on improvement-target identification, cause analysis,
change-guidance quality, and processing cost will
be measured across RAG architectures. The results
will establish a common set of essential observations
and optional architecture-specific extensions,
balancing diagnostic effectiveness and logging cost.

\paragraph{WP4: Automate actionable configuration and source-change guidance.}
The final research stage will extend the diagnostic
service to generate concrete change guidance for
RAG agent operations. Based on identified improvement
targets and supporting execution evidence, the service
will specify configurable platform parameters,
recommended before-and-after values, and source-code
modification locations and instructions where
applicable. Each recommendation will include
verification conditions for checking the intended
effect after implementation. 


\section{Conclusion}

This study presents an automated service for RAG-agent
improvement diagnosis and evidence-based guidance.
Across 200 controlled cases, RAG-specific diagnosis
improved report quality by 12.24 points, with a further
19.80-point gain from extended observation and analysis.
Log-format standardization alone showed no improvement.

Future work will validate diverse RAG architectures,
identify essential logging steps, and automate
configuration and source-code improvement guidance.


\end{document}